\documentclass{article}
\usepackage{style}
\usepackage{shortcuts}

\title{Optimal  Distributed Exact Sampling of Colorings of Trees}
\author{Varsha Dani\thanks{Rochester Institute of Technology} \and Florian Schager\thanks{Institute of Algorithms and Theory, TU Graz. This research was funded in whole or in part by the Austrian Science Fund (FWF) \url{https://doi.org/10.55776/P36280} and \url{https://doi.org/10.55776/I6915}. For open access purposes, the author has applied a CC BY public copyright license to any author-accepted manuscript version arising from this submission.} \and Tijn de Vos\samethanks[2] }
\date{}

\begin{document}

\maketitle

\begin{abstract}
    In this paper, we consider the problem of sampling a uniformly random proper coloring of a tree. 
Our main contribution is a distributed Las Vegas algorithm that samples a random proper $q$-coloring exactly from the uniform distribution, in any unrooted tree and for any $q \geq 3$.
The previous best algorithm for sampling random $q$-colorings for any $q \geq 3$ takes $\mathcal{O}(\log^2 n)$ rounds and samples exactly only in rooted trees, while for unrooted trees its output is only approximately uniform \cite{DaniV26}.
Our new algorithm terminates after $\mathcal{O}(\log_q n)$ rounds of \CONGEST with high probability.
The runtime is asymptotically optimal due to the $\Omega(\log_q n)$-round lower bound that holds even for approximate sampling in the stronger \LOCAL model \cite{FengSY20}.

\end{abstract}

\tableofcontents

\newpage

\section{Introduction}

In this work, we present distributed algorithms that sample exactly from the uniform distribution over all proper $q$-colorings of a fixed tree $T$.
Our main result is a randomized Las Vegas algorithm that samples a uniformly random $q$-coloring, for any $q \geq 3$, in an unrooted $n$-vertex tree $T$ within $\mathcal{O}(\log_q n)$ rounds of \CONGEST, with high probability.
Before we go into details about the techniques behind our algorithm, we introduce the model of computation.

\paragraph{The \CONGEST model.}

We work in the classical message-passing model of distributed computing, the \CONGEST model.
The communication network is modeled as an undirected graph $G = (V,E)$, where the vertices of the graph represent processors and the edges communication channels.
Communication happens in synchronous rounds.
Initially, the vertices have no information about the topology of the network.
In each round, each vertex may perform arbitrary local computation and send a message of size at most $\Oo(\log n)$ to each of its neighbors.
Each vertex comes equipped with a unique $\mathcal{O}(\log n)$-bit identifier and has access to an unlimited source of true randomness.

\paragraph{Distributed sampling of random colorings.} 
Several works~\cite{FengYin18,FHY18,FischerG18,FengSY20} tackled the problem of distributed sampling of locally checkable labelings, with particular focus on sampling random colorings. Most of the results are for the regime of $q\ge \alpha\Delta$ (for some constant $\alpha >1$), with the best round complexity, $\Oo(\log n)$ coming from Fischer and Ghaffari~\cite{FischerG18} when the number of colors is at least $(2+\epsilon) \Delta$.
Considering $q \geq \Delta + 1$ is natural, since this implies a vertex coloring always exists. However, $\Delta$ can be as large as $n$, while the chromatic number of $G$ can be as small as $2$. 
To address this gap, Dani and Vitko~\cite{DaniV26} considered the question for $q\ge 3$ on trees, where they attained an $\Oo(\log^2 n)$-round \CONGEST algorithm. The lower bound for sampling a uniform proper $q$-coloring, for any fixed $q$, is $\Omega(\log n)$ rounds~\cite{FengSY20}, which holds even for approximate sampling on paths. 
This gap between upper and lower bounds raises the following question.  

\begin{mdframed}
    \centering
    \textbf{Question 1:} 
    \textit{Can we sample a uniformly random $q$-coloring in $\Oo(\log n)$ \CONGEST rounds for $q< \Delta$?}
\end{mdframed}

\paragraph{Parametrizing by the size of the palette.}
Question 1 focuses on $\Oo(\log n)$, since $\Omega(\log n)$ is a lower bound on the round complexity, which even holds on paths~\cite{FengSY20}. However, this is not the complete story. $\Omega(\log n)$ is only a valid lower bound when $q$ is small: for larger $q$, correlations decay quicker. This is easy to see: on any graph on $n$ vertices, with $q=n^3$ colors, in 0 rounds, every node can sample a uniformly random color. With high probability, there are no repeated colors, hence the coloring is valid, and nearly uniform among all valid $q$-colorings (in fact the distribution is within $1/n$ total variation distance of the uniform distribution). So for large $q$, we know the lower bound does not hold. In fact, the correlations between two vertices decay by a factor of $1/(q-1)$ per step on a path and tracking the dependency on $q$ explicitly in the proof of \cite[Theorem 5.1]{FengSY20} establishes $\Omega(\log_q n)$ as a lower bound valid for all $q \geq 3$. 
By introducing $q$ as a parameter, a nearly matching upper bound on paths follows with existing techniques: Dani and Vitko \cite{DaniV26} presented an $\mathcal{O}(\log n \log^* n)$-round algorithm for sampling uniform $q$-colorings on paths. Explicitly tracking the dependence on $q$, it can in fact be seen to be an $\Oo (\log_q n \log^* n)$-round algorithm.
Fischer and Ghaffari~\cite{FischerG18} show that one can approximately sample a $q$-coloring in $\Oo (\log_{q/\Delta} ( n/\eps) )$ rounds whenever $q = \alpha\Delta$ for any $\alpha>2$.\footnote{They state their result without specifying the dependency of the round complexity on $q$. This statement follows directly from their proof.}
However, in the regime where $q < \Delta$, the story is much less clear.
Hence we ask the following question. 

\begin{mdframed}
    \centering
    \textbf{Question 2:} 
    \textit{Can we sample a uniformly random $q$-coloring in $\Oo (\log_q n)$ \CONGEST rounds for $q< \Delta$?}
\end{mdframed}

\subsection{Our Contributions}

In this paper, we answer both Question 1 and 2 affirmatively on trees.
In particular, we give a distributed algorithm that, for any $n$-vertex tree $T$, outputs a proper $q$-coloring sampled exactly from the uniform distribution over all proper $q$-colorings of $T$.
The algorithm terminates with high probability after $\mathcal{O}(\log_q n)$ rounds of \CONGEST, which matches the $\Omega(\log_q n)$ lower bound for \emph{constructing} any proper $q$-coloring in the stronger \LOCAL model \cite{Linial92,CoiteuxRoyEtAl24}.

\begin{restatable}{theorem}{ThmUnrooted}\label{thm:main_unrooted}
    For any $q \geq 3$, there is a randomized Las Vegas algorithm that on any (unrooted) $n$-vertex tree $T$ samples a $q$-coloring of $T$ from the uniform distribution of all proper $q$-colorings of $T$.
    The algorithm terminates after $\Oo(\log_q n)$ rounds of \CONGEST with high probability.
\end{restatable}

Notably, the output distribution of our algorithm is \emph{exactly} the uniform distribution over all proper $q$-colorings, even on \emph{unrooted} trees. 
Previously, algorithms for exactly sampling from the uniform distribution for arbitrary $q \geq 3$ were only known for rooted trees \cite{DaniV26} and with a slower runtime of $\Oo(\log^2 n)$ rounds.
For unrooted trees, the closest related work gives an $\mathcal{O}(\log^2 n)$-round algorithm \cite{DaniV26} which samples random $q$-colorings for any $q \geq 3$ from a distribution that is $\varepsilon$-close to the uniform distribution in total variation distance.

\paragraph{Other graph classes.}
In order to completely answer Question 1, we need to consider graphs where the chromatic number is lower than $\Delta$, and hence colorings with $q \ll \Delta$ exist. 
After finding the optimal round complexity for sampling in trees, the next goal is to consider a slight generalization. Natural candidates are graphs with constant chromatic number, e.g., graphs with constant arboricity or bipartite graphs. We can then further restrict to high girth graphs to make it more tree-like\footnote{We note that high girth alone does not suffice, since for every $g$ and $q$, there is a graph with girth at least $g$ that is not $q$-colorable~\cite{Erdos59}.}. 
In the literature, Hayes, Vera and Vigoda~\cite{HVV15} showed that sequential Glauber dynamics for planar graphs mixes in polynomial time whenever $q = \Omega(\Delta / \log \Delta)$.
On the other hand, a very recent preprint \cite{Galanis26} shows that for all $\Delta > q \geq 3$, approximately counting proper $q$-colorings is NP-hard even on bipartite graphs of maximum degree at most $\Delta$.
In addition, we have found a counterexample, which shows that in bipartite, low arboricity graphs with high girth there cannot be a sampling algorithm with running time $o(n/\Delta)$ unless $q =\Omega(\Delta/ \log n)$. The graphs in this counterexample are planar and have bounded treewidth. The lower bound holds even in \LOCAL. 
Hence, we answer Questions 1 and 2 negatively for general graphs.
We will include the formal statement and proof in a later version of this manuscript. 

\paragraph{Computing a proper coloring.}
Computing a proper vertex coloring is a fundamental problem in distributed computing, see, e.g.,~\cite{Linial92,CLP18,BKM20,HKMT21,Maus21,FuchsK23,HM24}.
Here, we review the state of the art on trees in the \CONGEST model. 
In rooted trees, Cole and Vishkin give a deterministic $\Oo(\log^* n)$-round \CONGEST algorithm for computing a proper $3$-coloring~\cite{ColeV86}.
For unrooted trees, Linial established a worst-case lower bound of $\Omega(\log n)$ rounds for computing a proper $3$-coloring, even in
the \LOCAL model~\cite{Linial92}. Coiteux-Roy et al.\ extended this lower bound to randomized (Monte Carlo) algorithms~\cite{CoiteuxRoyEtAl24}.
A deterministic algorithm using the \textsc{Rake} and \textsc{Compress} graph decomposition technique gives an upper bound matching this lower bound for constant $q$ (see, e.g.,~\cite{BBKOS23}).
For larger $q$, Barenboim and Elkin~\cite{BE13} give a deterministic $q$-coloring algorithm in $\Oo(\log_q n+\log^*n)$ rounds.
As a corollary, the algorithm of~\Cref{thm:main_unrooted} also outputs a proper $q$-coloring, showing that with randomization the bound of \cite{BE13} does not need the $\log^* n$ term.
Furthermore, for $q \geq \Delta$ there is a randomized distributed algorithm by Chang, Kopelowitz and Pettie \cite{CKP19} that computes a $\Delta$-coloring in any tree of maximum degree $\Delta \geq 55$ in $\mathcal{O}(\log_\Delta \log n + \log^{\ast} n)$ rounds.
This result shows that for the regime of $q \geq \Delta$, constructing a single proper coloring can be much easier than sampling a random coloring, where the $\Omega(\log_q n)$ lower bound still applies.

\subsection{Related work}

\paragraph{Sequential Sampling of Proper Graph Colorings.}

The problem of sampling random colorings in graphs has been widely studied in the sequential setting, both for approximate sampling~\cite{Jerrum95,Vigoda00,CDMPP19,CarlsonV25} and for exact sampling~\cite{BhandariC22,DLYZ26}. 
In the sequential setting, the results are for general graphs, as there is a trivial linear-time algorithm for sampling uniform proper colorings in trees:
Root the tree, give the root a uniformly random color and let each child pick a uniform color that is different from its parent color.

In general graphs, Glauber dynamics are a popular tool for sampling random colorings.
The idea is to start with an arbitrary coloring, perform a sequence of random local color flips and show that after a certain number of flips (the \emph{mixing time}) the resulting distribution is approximately uniform.
In \cite{Jerrum95} it is shown that there are dynamics for sampling $q$-colorings that converge in polynomial time to the uniform distribution in any graph of maximum degree $\Delta$ such that $q > 2\Delta$.
Subsequent work \cite{Vigoda00,CDMPP19,CarlsonV25} continued to lower the required number of colors culminating in the bound $q > (1 + 1/e + \varepsilon) \Delta \approx 1.368\Delta$ (for sufficiently large $\Delta$) from the very recent preprint \cite{Yang26}.
A long-standing conjecture~\cite{Jerrum95} stating that the threshold for polynomial mixing time of Glauber dynamics stands at $q \geq \Delta + 2$ was recently claimed to be resolved in a (mostly AI-generated) preprint \cite{hexagon:2612.00325v3}, where it is claimed that Glauber dynamics mixes in polynomial time whenever $q \ge \Delta +2$ and $\Oo_{\eta} (n\log n)$ time when $q \geq (1+\eta)\Delta$.
On trees, Glauber dynamics mixes in $n^{\Oo(1 + \Delta / (q \log \Delta))}$ steps for every $q \geq 3$~\cite{LMP09}, which is tight up to the constant in the exponent on complete trees~\cite{GJK08,LMP09}, where the mixing time undergoes a phase transition at $q \approx \Delta / \ln \Delta$~\cite{TVVY10}.

\paragraph{Distributed Color Sampling.}
Sampling random colorings has also received plenty of attention in distributed models of computation~\cite{FengYin18,FHY18,FischerG18,FengSY20,feng2021distributed,CarlsonFV24,DaniV26}. 
Feng, Sun, and Yin~\cite{FengSY20} introduced LubyGlauber and LocalMetropolis. 
For any fixed $\eta > 0$, the LocalMetropolis algorithm samples proper $q$-colorings within total variation distance $\varepsilon$ of the uniform distribution in $\mathcal{O}(\log (n / \varepsilon))$ rounds whenever $q \geq (2 + \sqrt{2} + \eta)\Delta$ and $\Delta \geq 9$.
Their LubyGlauber algorithm achieves the same result in $\Oo(\Delta\log(n/\varepsilon))$ rounds when $q\ge(2+\eta)\Delta$.
Fischer and Ghaffari's Local Glauber dynamics~\cite{FischerG18} and, independently, Feng, Hayes, and Yin's Lazy Local Metropolis algorithm~\cite{FHY18} achieve $\Oo(\log(n/\varepsilon))$ rounds at the same palette threshold. 
Lazy Local Metropolis also achieves this round bound for $q\ge(\alpha^\star+\eta)\Delta$ on graphs of girth at least nine and sufficiently large maximum degree, where $\alpha^\star=\exp(1/\alpha^\star)\approx 1.763$.
Feng, Hayes and Yin~\cite{feng2021distributed} subsequently proved that, whenever $q > \Delta$, there exists a parallel implementation of the single-site Metropolis chain that speeds it up by a factor $\Omega(n)$.
In particular, this applies to the recently claimed proof~\cite{hexagon:2612.00325v3} of Jerrum's conjecture, which implies an $\mathcal{O}(\log n)$ round complexity for distributed approximate sampling in the regimes where that result gives $\Oo(n\log n)$ mixing.
Carlson, Frishberg, and Vigoda~\cite{CarlsonFV24} use distributed flip dynamics to prove an $\mathcal{O}(\log n)$ mixing time on general graphs for $q>(11/6-\delta)\Delta$ for some absolute constant $\delta>0$, although their stationary distribution is not the uniform distribution.
For exact sampling, Feng and Yin~\cite{FengYin18} use the strong spatial mixing result of Gamarnik, Katz, and Misra~\cite{GKM15} for list colorings to obtain an $\Oo(\log^3 n)$-round algorithm on triangle-free graphs when $q\ge\alpha\Delta$ for fixed $\alpha>\alpha^\star$. The algorithm succeeds with high probability and is exactly uniform conditioned on success. 
Further, a work by Fu, Jiang and Yin~\cite{FJY26} shows how to transform the Feng-Yin sampler into a zero-error Las Vegas sampler with polylogarithmic overhead in \LOCAL.
On trees, Chen, Liu, Mani, and Moitra~\cite{CLMM23} establish exponential strong spatial mixing (SSM) for $q\ge\Delta+3$ and $\Delta\ge3$. Combined with a general SSM-to-sampling reduction of Feng and Yin~\cite{FengYin18} this establishes $\Oo (\log^3 n)$-round exact sampling for $q$-colorings on trees for constant $\Delta$ and $q$ such that $q\ge \Delta+3$. A recently announced result by D'Ambrosio~\cite{hexagon:2612.04960v1} claims to show strong spatial mixing for $q\ge\Delta+1$ on trees, which would extend the $\Oo (\log^3 n)$-round exact sampling time bound to $q\ge \Delta+1$.

For a lower bound, even on paths, sampling within total variation distance $\varepsilon<1/3$ of uniform in \LOCAL requires $\Omega(\log n)$ rounds for any fixed $q\ge3$~\cite{FengSY20}.

\paragraph{Local Distributed Sampling for other LCL problems.}
Distributed sampling algorithms have also been studied for other LCL problems. 
Feng, Sun and Yin~\cite{FengSY20} posed the question of whether sampling a random solution to an LCL problem is harder than finding one, and showed a strong negative result: there are families of graphs $G$ with maximum degree 6, for which distributedly sampling a uniformly random independent set can take up to $\Omega(\mathrm{diam}(G))$ rounds of communication. As a simple corollary, an $\Omega(\mathrm{diam}(G))$ lower bound also holds for sampling random \emph{maximal} independent sets (MIS) in graphs of constant degree.  In contrast, MIS can be computed in $\mathcal{O}(\log^{\ast} n)$ rounds of \LOCAL in constant-degree graphs \cite{GPS88}, and computing an independent set needs no communication---all nodes can simply output zero.
However, the lower bound does not apply to trees and whether there is a polylogarithmic-round distributed algorithm for sampling a uniformly random MIS on trees is an interesting open question.
On the positive side, Pemmaraju and Sobel \cite{PS23} combine existing Markov chains with coupling from the past and bounding chains in order to get exact sampling algorithms for weighted local CSPs.
They apply their technique to obtain $\mathcal{O}(\log n)$-round \CONGEST algorithms for exactly sampling weighted independent sets and weighted dominating sets.
An open question in their paper asks whether there exists a logarithmic-time distributed algorithm for exactly sampling uniform colorings from a palette of size $\mathcal{O}(\Delta)$.
In this work we partially answer their question affirmatively by providing such algorithms for trees and every $q \geq 3$.

\subsection{Our Technique in a Nutshell}

In this work, we present three main algorithms.
We begin with a warm-up and show that in \emph{rooted trees}, there is a simple algorithm (\Cref{alg:optimal_sampler_rooted}) for uniformly sampling proper colorings.
Secondly, we show that we can circumvent the assumption that every node knows its parent in the tree with a two-stage algorithm (\Cref{alg:exact_sampler_unrooted_trees}) that samples uniformly random proper colorings in \emph{unrooted} trees, for any $q \geq 4$.
To complete the picture, we also provide an algorithm (\Cref{alg:3_coloring_sampler}) specialized for the $q = 3$ case in unrooted trees.

\paragraph{A simple algorithm for rooted trees.}
Before we prove \Cref{thm:main_unrooted} for general (unrooted) trees, we consider the case of rooted trees (\cref{thm:rooted}). 
For this algorithm we assume that every node knows its parent in the tree.
Having access to this additional structure allows for a very simple algorithm:
\begin{itemize}[nosep]
    \item The root $r$ picks a random color $\chi(r)$ from $[q]$. 
    \item Every other node $v\in V\setminus\{r\}$ picks a candidate color $d(v)$ from $[q-1]$. 
    \item Let $p$ denote the parent of $v$. We inductively define
    \[
        \chi(v) = 
        \begin{cases}
            d(v), & \text{if } d(v) \neq \chi(p), \\
            q, & \text{otherwise}.
        \end{cases}
    \]
\end{itemize}
In order for a vertex $v$ to compute its color $\chi(v)$, it might need to look at the candidate colors of several nodes on the path from $v$ to the root.
However, $v$ does not always need to learn all the colors on its path to the root.
Instead it may stop the search early, if it finds an ancestor $w$ such that $d(w) \neq d(v)$.
Then it can compute its color by alternating $q$ and $d(v)$ on the path between $w$ and $v$ starting with color $d(v)$ for the child of $w$.
Otherwise, it finds the color $\chi(r)$ of the root and alternates colors on the path between $v$ and $r$.
The length of any such path is at most $\Oo(\log_q n)$ with high probability. 
In \Cref{sec:rooted} we formally show that this algorithm indeed samples exactly from the uniform distribution over all proper $q$-colorings and terminates in $\mathcal{O}(\log_q n)$ rounds of \CONGEST, with high probability.

\paragraph{A two-stage algorithm.}

Next we consider unrooted trees, and assume a palette of $q\ge 4$ colors. 
We use a two-stage approach, by partitioning the color space $[q]$ into approximately $\sqrt{q}$ groups of roughly equal size.
In the first stage, each vertex samples a group of colors.
In the second stage, vertices that sampled different groups can act independently and sample a color among the colors of their selected groups.
For the purpose of exposition we consider the case $q = 4$ here.
We split the colors $\{1,2,3,4\}$ into two groups $A=\{1,2\}$ and $B=\{3,4\}$. 
\begin{itemize}[nosep]
    \item \textbf{Stage 1: Sample groups} 
    \begin{itemize}
        \item Activate each edge with probability $p = 1/3$ and consider the forest $F$ on the activated edges.
        \item Root each tree in $F$ at an arbitrary vertex. 
        \item Sample a group from $\{ A, B \} $ for each root and propagate it to a proper $2$-coloring of its tree.
    \end{itemize}
    \item \textbf{Stage 2: Sample colors within each group}
    \begin{itemize}
        \item Consider the forest $F_A$ ($F_B$) on the vertices with group label $A$ (respectively $B$). 
        \item Root each tree in $F_A$ ($F_B$) at an arbitrary vertex.
        \item Sample a color from $\{ 1, 2 \} $ ($\{ 3, 4 \} $) for each root and propagate it to a proper $2$-coloring of its tree.
    \end{itemize}
\end{itemize}

The activation probability is crucial to ensure that the group labels are sampled from the correct distribution of the group labels in a uniformly random proper $4$-coloring.
For a vertex $v$ with parent $w$, the marginal probability $p_{X,Y} :=\mathbb{P}[g(v) = X | g(w) = Y]$ of their group labels $g(v)$ and $g(w)$ needs to satisfy $p_{X,Y} = \frac{2 - \mathds{1}[X = Y]}{3}$.
A simple calculation then shows that setting $p = 1/3$ gives the correct distribution.
For general $q$ we will set $p \approx 1 / \sqrt{ q }$.
Furthermore, if $q$ is not a perfect square some additional care needs to be taken to balance out the inevitable slight differences in group sizes.
Since both the edge activation probability and the probability that two adjacent vertices receive the same group label are of order $\Theta(1 / \sqrt{ q })$, in both stages, each component of the respective forest has diameter at most $\mathcal{O}(\log_q n)$, with high probability.
Since we can elect a root of each tree of the forests in diameter time, this directly yields the bound on the round complexity of the algorithm.
We refer to \Cref{sec:unrooted_4} for the complete algorithm for general $q$ and a formal proof of its correctness.

\paragraph{Optimized \textsc{Rake} and \textsc{Compress} for Sampling $3$-Colorings.}
The previous two-stage approach hits a natural barrier at $q = 4$. 
With just three colors available there does not appear to be a useful way to subdivide the color space further.
Therefore, we present an alternative approach relying on a variant of the classical \textsc{Rake} and \textsc{Compress} graph decomposition technique \cite{MillerReif}.
A \textsc{Rake} operation removes all vertices of degree at most one, while \textsc{Compress} compresses all paths consisting only of degree-two vertices.
For our algorithm, we will use a modified version of the \textsc{Compress} operation.
A previous implementation~\cite{DaniV26} of \textsc{Rake} and \textsc{Compress} required $\Oo(\log n)$ iterations, where each iteration took $\Oo(\log n)$ rounds. 
In our algorithm, we modify the decomposition such that sampling the colors for all vertices removed in a single iteration can now be done in constant rounds without asymptotically increasing the number of iterations to decompose the graph.
The additional trick that we use is the following observation about the marginal color probabilities of two vertices $u, w$ at distance two:
We can let $u$ and $w$ sample their colors independently of each other with probability $3 / 4$, while ensuring that in the other case they always receive the same color.
This observation lets us break the graph into smaller components.
We may let each vertex that could be compressed in the current iteration decide whether to drop out of the graph with probability $3 / 4$, or place the constraint that its two neighbors must receive the same color with probability $1 / 4$.
To make the idea work, we also need to compute an initial arbitrary proper $3$-coloring as a schedule to ensure that every \textsc{Compress} operation acts on an independent set of vertices.
We present the full algorithm and a proof of its correctness in \Cref{sec:unrooted_3}. 
Finally, we note that this algorithm could be generalized to arbitrary $q \geq 3$, but its runtime would not attain the optimal $\mathcal{O}(\log_q n)$ bound, as the \textsc{Rake} and \textsc{Compress} approach inherently needs $\Omega(\log n)$ rounds and does not improve with larger $q$.
To wit, consider a complete binary tree, which requires $\Theta(\log n)$ iterations.
Therefore we present it only as an algorithm for sampling proper $3$-colorings in this paper, as the case $q \geq 4$ is already covered by the faster two-stage algorithm.
Combining both algorithms then yields our main result of \Cref{thm:main_unrooted}.

\subsection{Notation and Preliminaries}

For any positive integer $q$, we write $[q]$ to denote the set $\{ 1,2,\dots,q \} $.
For any graph $G = (V,E)$, we write $\mathrm{diam}(G)$ to denote the diameter of the graph.
For any subset of vertices $W \subseteq V$ and any vertex $v \in W$ we write $\mathrm{deg}_W(v)$ to denote the degree of $v$ in the vertex-induced subgraph $G[W]$.
Further, we write $\mathds{1}[A]$ to denote the indicator function of an event $A$.

\paragraph{Distributions.}

For any positive integer $q \geq 2$ and any forest $F$, we write $\pi_{q,F}$ to denote the uniform distribution over all proper $q$-colorings of $F$.
Further, we use the \emph{total variation distance} between two distributions to measure how close the output distribution of an algorithm is to the true uniform distribution $\pi_{q, F}$.

\begin{definition}[Total variation distance]
    Let $\Omega$ be a finite set and $\mu,\pi$ two discrete probability distributions over $\Omega$. Then, we define the total variation distance $d_{TV}(\mu,\pi)$ between $\mu$ and $\pi$ as
    \[
        d_{TV}(\mu,\pi) := \frac{1}{2} \sum_{\omega \in \Omega} \lvert \mu(\omega) - \pi(\omega) \rvert. 
    \]
\end{definition}

\begin{fact}
    For any two probability distributions $\mu$ and $\pi$ on a finite set $\Omega$ it holds that
    \[
        d_{TV}(\mu,\pi) = \max_{A \subseteq \Omega} \lvert \mu(A) - \pi(A) \rvert. 
    \]
\end{fact}

A distributed \emph{Las Vegas} algorithm for exactly sampling uniform $q$-colorings of trees is a randomized algorithm that, on any tree $T$, terminates with probability $1$ and whose output $\chi$ satisfies $\chi \sim \pi_{q,T}$.
In particular, the output is always a proper $q$-coloring and only the number of rounds until termination is a random variable.
All of our runtime bounds hold with \emph{high probability}, that is, there is a constant $c \geq 1$ such that the algorithm terminates with probability at least $1 - n^{-c}$ within the prescribed runtime bound.

\section{A Simple Algorithm for Rooted Trees}\label{sec:rooted}

As a warm-up, we show that it is possible to sample exactly from the uniform distribution over all proper $q$-colorings in rooted trees.
First, we provide a simple top-down sampler (\Cref{alg:simple_diameter_sampler}) which runs in diameter time and returns a random $q$-coloring sampled from the uniform distribution over all proper $q$-colorings, for any $q \geq 2$.
We will use it as a subroutine in our main sampling algorithms.
Next, as the main result of this section we show that for $q \geq 3$ it is possible to achieve the same result much faster.
We show that \Cref{alg:optimal_sampler_rooted} produces a uniformly random $q$-coloring in just $\mathcal{O}(\log_q n)$ rounds of \CONGEST, which is asymptotically optimal due to the $\Omega(\log_q n)$ lower bound \cite{FengSY20}, which already holds for the easier problem of approximately sampling from the uniform distribution.

\begin{algorithm*}[ht!]
	\caption{Simple top-down sampler for rooted trees}
    \label{alg:simple_diameter_sampler}
	\begin{algorithmic}[1]
	\Statex \textbf{Input:} A $n$-vertex tree $T = (V,E)$, rooted at $r \in V$.
    \Statex \textbf{Output:} A proper $q$-coloring $\chi$ of $T$ such that $\chi \sim \pi_{q,T}$.
    \Statex
    \Procedure{TopDownSampler}{$v, q, T$}
    \If{$v = r$}
    \State Sample $\chi(v) \sim \mathrm{Uniform}([q])$ and send $\chi(v)$ to all your children in $T$.
    \Else
    \State Wait until you receive $\chi(w)$ from parent $w$ in $T$.
    \State Sample $\chi(v) \sim \mathrm{Uniform}([q] \setminus \{ \chi(w) \})$ and send $\chi(v)$ to all your children in $T$.
    \EndIf
    \State \Return $\chi(v)$
    \EndProcedure
    \end{algorithmic}
\end{algorithm*}

\begin{lemma}
    \label{lem:top_down_sampler}
    For any $n$-vertex tree $T$ with diameter $D$ and any $q \geq 2$, \Cref{alg:simple_diameter_sampler} samples a random $q$-coloring of $T$ from the uniform distribution over all proper $q$-colorings of $T$. The algorithm terminates after $\mathcal{O}(D)$ rounds of \CONGEST.
\end{lemma}

\begin{proof}
    There are exactly $q(q-1)^{n-1}$ proper $q$-colorings of $T$. It is easy to see that \Cref{alg:simple_diameter_sampler} returns every possible proper coloring with equal probability.
\end{proof}

Next, we present \Cref{alg:optimal_sampler_rooted}. In \Cref{thm:rooted}, we show that the distribution governing the output of \Cref{alg:optimal_sampler_rooted} equals the distribution of the top-down sampler of \Cref{alg:simple_diameter_sampler}.

\begin{restatable}{theorem}{ThmRooted}\label{thm:rooted}
    For any $q \geq 3$, there is a randomized Las Vegas algorithm that on any rooted $n$-vertex tree $T$ samples a $q$-coloring of $T$ from the uniform distribution of all proper $q$-colorings of $T$.
    The algorithm terminates after $\Oo(\log_q n)$ rounds of \CONGEST with high probability.
\end{restatable}

\begin{proof}
    First we describe a random process that produces a uniformly random $q$-coloring and then we show that this process can be efficiently implemented in the \CONGEST model.
    The root $r$ selects a number $d(r)$ from $[q]$ uniformly at random and sets $\chi(r) = d(r)$.
    Every other vertex $v$ selects a number $d(v)$ from $[q - 1]$ uniformly at random.
    Let $p(v)$ denote the parent of $v$ in $T$ and inductively define
    \[
        \chi(v) = 
        \begin{cases}
            d(v), & \text{if } d(v) \neq \chi(p(v)), \\
            q, & \text{otherwise}.
        \end{cases}
    \]
    Note that for any vertex $v \neq r$ and any two colors $c \neq c'$ it holds that 
    \[     
        \mathbb{P}[\chi(v) = c | \chi(p(v)) = c'] = \frac{1}{q - 1}.
    \]
    Furthermore, if we condition on the color of $p(v)$, then $\chi(v)$ is independent of all colors outside of the subtree rooted at $v$.
    Hence, this random process follows the same distribution as the top-down sampler in \Cref{alg:simple_diameter_sampler} and therefore produces a uniformly random $q$-coloring of $T$.

    Next, we describe a \CONGEST procedure that efficiently computes $\chi(v)$ for every $v \in V(T)$.
    Let $v =: p_0(v), p_1(v),\dots,p_\ell(v) = r$ denote the sequence of direct ancestors of $v$ in $T$.
    Observe that in order to compute the value of $\chi(v)$ it suffices to find the first vertex $p_i(v)$ in this chain that satisfies $d(p_i(v)) \neq d(p_{i-1}(v))$, or the root $r$, if such a vertex does not exist.
    In the first case, this implies that $d(p_{i-1}(v)) \neq \chi(p_i(v))$ and therefore $\chi(p_{i-1}(v)) = d(p_{i-1}(v))$.
    In the second case, $v$ knows that $\chi(r) = d(r)$.
    Thus, in both cases, $v$ can inductively determine all colors of the vertices $p_j(v)$ for $j < i$ in the chain by alternating colors between $q$ and $d(v)$.
    For a pseudocode summary of the algorithm we refer to \Cref{alg:optimal_sampler_rooted}.

    Finally, we show that the algorithm terminates after $\mathcal{O}(\log_q n)$ rounds, with high probability.
    For any chain of ancestors of length $\ell + 1$, the probability that all vertices pick the same number $d \in [q - 1]$ is at most $(q-1)^{-\ell}$.
    Setting $t = 1 + \lceil 2 \log_{q - 1} (n / \varepsilon) \rceil$ yields a probability of at most $\varepsilon / n$ for such a chain of length $t$ to occur.
    Choosing $\varepsilon = n^{-c}$ for a fixed constant $c$ then yields the high probability claim.
    We note that for any fixed $t$, there are at most $n$ ancestor chains of length $t$, as they are uniquely determined by their starting point.
    Thus, a union bound shows that with probability at least $1 - \varepsilon$ there is no chain of ancestors of length $t$, where all vertices in the chain pick the same number $d$.
    Finally, we argue that this information can be gathered at every vertex in $t$ rounds of \CONGEST.
    Initially, all vertices are set as active.
    In the first round, each vertex $v$ samples the value $d(v)$ and sends it to its children.
    Then, in round $i \geq 1$, each active vertex $v$ receives the value $d(p_{i}(v))$ and sends it along to its children.
    If $d(p_{i}(v)) \neq d(v)$ or $p_i(v) = r$, then $v$ computes its own color, forwards the differing value and deactivates itself.
    Thus, the procedure terminates after $t$ rounds with high probability.
\end{proof}

\begin{algorithm*}[ht!]
	\caption{Optimal sampler for rooted trees}
    \label{alg:optimal_sampler_rooted}
	\begin{algorithmic}[1]
	\Statex \textbf{Input:} A $n$-vertex tree $T = (V,E)$ rooted at $r \in V$.
    \Statex \textbf{Output:} A proper $q$-coloring $\chi$ of $T$ such that $\chi \sim \pi_{q,T}$.
    \Statex
    \Procedure{RootedSampler}{$v, q, T$}
    \If{$v = r$}
        \State Sample $\chi(v) \sim \mathrm{Uniform}([q])$ and send $(\chi(v),r)$ to all children of $v$ in $T$.
    \Else
        \State Sample $d(v) \sim \mathrm{Uniform}([q - 1])$ and send $(d(v),v)$ to all children of $v$ in $T$.
        \State Set $p(v) := d(v), x := v, i = 0$
        \While{$p(v) = d(v)$ and $x \neq r$}
            \State Receive $(d,w)$ from parent $p$ in $T$.
            \State $p(v) \gets d, x \gets w, i \gets i + 1$.
            \State Send $(d,w)$ to all your children in $T$.
        \EndWhile
        \IfThen{$p(v) = d(v)$}{$i \gets i + 1$}
        \IfThenElse{$i$ is odd}{$\chi(v) \gets d(v)$}{$\chi(v) \gets q$.}
    \EndIf
    \State \Return $\chi(v)$
    \EndProcedure
    \end{algorithmic}
\end{algorithm*}

\section{A Two-Stage Algorithm for Unrooted Trees using $q\ge 4$ Colors}\label{sec:unrooted_4}
The main result of this section shows that it is not necessary to provide the algorithm with an orientation towards the root.
In fact, there is an algorithm that samples from the uniform distribution over all proper $q$-colorings in unrooted trees in the same runtime.

\begin{restatable}{theorem}{ThmUnrootedFour}\label{thm:unrooted_at_least_4}
    For any $q \geq 4$, there is a randomized Las Vegas algorithm that on any $n$-vertex tree $T$ samples a $q$-coloring of $T$ from the uniform distribution over all proper $q$-colorings of $T$.
    The algorithm always outputs a proper $q$-coloring and terminates after $\Oo(\log_q n)$ rounds
    of \CONGEST with high probability.
\end{restatable}

\begin{proof}[Proof of \Cref{thm:unrooted_at_least_4} for perfect squares.]
    We first show the claim for every $q = k^2$ for some positive integer $k \geq 2$.
    All of the core structural ideas needed to prove the general case are already present in this special case and the restriction of $q$ permits us to present these ideas without obscuring them behind tedious calculations.
    The algorithm proceeds in two stages:
    We split the color palette $C = [q]$ into $k$ groups $C_1,\dots,C_k$ of equal size.
    First, for each vertex $v$, we sample the group out of which it will draw its final color in the second stage.
    The goal of the first stage is to ensure that the group labels follow the same distribution as first sampling a random $q$-coloring uniformly at random and then assembling the colors into groups of equal size.
    In the second stage, each vertex $v$ that has been assigned to group $C_i$ picks one of the $k$ colors in $C_i$ and outputs it as its final color.
    Note that the colors of two adjacent vertices with different group labels are now independent conditioned on the group labels and thus each vertex only needs to consider its own connected component in the graph induced by the vertices with the same group label.
    To ease with notation, we will identify both the set of groups, as well as each individual group with $[k]$.
    In this language, each vertex draws labels $g(v)$ and $c(v)$ from $[k]$ and returns $(g(v),c(v)) \in [k] \times [k]$ as its final color.
    For a pseudocode summary of the algorithm, we refer to \Cref{alg:exact_sampler_unrooted_trees}.
    In the first stage, we activate each edge in $T$ independently with probability $1/(k + 1)$.
    Let $A$ denote the set of activated edges and consider the subgraph $T_A = (V, A)$.
    In each component of $T_A$, we elect a root and then run \Cref{alg:simple_diameter_sampler} on each component in parallel.
    Let $\pi_{q,T}$ denote the uniform distribution over all proper $q$-colorings of $T$.
    For any proper $q$-coloring $\chi$ of $T$, we write $g_\chi$ to denote the group labeling induced by $\chi$, that is $g_\chi(v) = i$ if and only if $\chi(v) \in C_i$.
    For the purposes of the analysis, we root $T$ at an arbitrary vertex $r$. Note that the algorithm does not need to root $T$.
    First, we show that
    \begin{equation}
        \label{eq:stage_one}
        \mathbb{P}[g = g_0] = \mathbb{P}_{\chi \sim \pi_{q,T}}[g_\chi = g_0].
    \end{equation}
    for any fixed group labeling $g_0: V \to [k]$.
    Now observe that there are $k$ possible colors for the root $r$ that are consistent with the group label $g_0(r)$.
    Further, for any vertex $v \neq r$ with parent $p$ in $T$, there are $k - \mathds{1}[g_0(p) = g_0(v)]$ possible colors consistent with $g_0$ given the color of $p$.
    Therefore we get that
    \[
        \mathbb{P}_{\chi \sim \pi_{q,T}}[g_\chi = g_0] = \frac{1}{q(q-1)^{n-1}} \cdot k \cdot \prod_{vp \in E} (k - \mathds{1}[g_0(p) = g_0(v)]) = \frac{1}{k} \cdot \prod_{vp \in E} \frac{k - \mathds{1}[g_0(p) = g_0(v)]}{q - 1}.
    \]
    Next, we analyze the distribution of the group label $g$ sampled in the first stage of \Cref{alg:exact_sampler_unrooted_trees}.
    According to \Cref{lem:top_down_sampler}, the labeling $g$ is a uniformly random proper $k$-coloring of $T_A$, conditioned on the choice of activated edges.
    In particular, the distribution of $g$ is independent of the choice of the root of any component in $T_A$.
    Hence, we assume without loss of generality that the root of each component in $T_A$ is chosen such that the parent of any vertex in $T_A$ is the same parent as in $T$.
    Fix an arbitrary component $C$ of $T_A$ and let $r_C$ denote its root.
    Then, we observe that by symmetry we have $\mathbb{P}[g(r_C) = g_0(r_C)] = 1 / k$.
    Furthermore, for any vertex $v \neq r$ with parent $p$ in $T$, the group label $g(v)$ is independent of all other labels outside of the subtree rooted at $v$, conditioned on the group label $g(p)$.
    Next, consider any vertex $v \neq r$ with parent $p$ in $T$.
    If $vp$ is active, and $g(p)$ has been fixed, then $g(v)$ is uniform on $[k] \setminus \{ g(p) \}$.
    Otherwise, $g(v)$ is independent of $g(p)$ and uniform on $[k]$.
    Hence, for any $i, j \in [k]$ with $i \neq j$ it holds that
    \[
        \mathbb{P}[g(v) = i | g(p) = j] = \mathbb{P}[vp  \text{ is active}] \cdot \frac{1}{k - 1} + \mathbb{P}[vp \text{ is not active}] \cdot \frac{1}{k} = \frac{1}{(k+1)(k-1)} + \frac{k}{k(k+1)} = \frac{k}{k^2 - 1}.
    \]
    On the other hand, we have
    \[
        \mathbb{P}[g(v) = i| g(p) = i] = \mathbb{P}[vp  \text{ is active}] \cdot 0 + \mathbb{P}[vp \text{ is not active}] \cdot \frac{1}{k} = \frac{k}{k(k+1)} = \frac{k-1}{k^2-1}.
    \]
    Therefore,
    \[
        \mathbb{P}[g = g_0] = \frac{1}{k} \cdot \prod_{vp \in E} \frac{k - \mathds{1}[g_0(p) = g_0(v)]}{k^2 - 1} = \mathbb{P}_{\chi \sim \pi_{q,T}}[g_\chi = g_0].
    \]
    In the second stage of the algorithm, we let vertices of different group labels sample their colors independently.
    To be more precise, for each possible group label $i$, we consider the subgraph $T_i$ induced by all vertices with group label $i$ and apply \Cref{alg:simple_diameter_sampler} on each component of $T_i$ in parallel.
    According to \Cref{lem:top_down_sampler}, this procedure selects one of the $k \cdot (k - 1)^{n' - 1}$ possible proper $k$-colorings of any component on $n'$ vertices with equal probability.
    Note that any coloring $\chi_0$ consistent with the previously fixed group labeling $g_0$ is a proper coloring of $T$ if and only if for every group $C_i$, the restriction of $\chi_0$ to the set of vertices with colors in $C_i$ is a proper $k$-coloring on this subgraph of $T$.
    Therefore, the coloring $\chi = (g,c)$ returned by \Cref{alg:exact_sampler_unrooted_trees} satisfies
    \begin{equation}
        \label{eq:stage_two}
        \mathbb{P}[\chi = \chi_0 \mid g = g_0] = \mathbb{P}_{\chi \sim \pi_{q,T}}[\chi = \chi_0 \mid g_\chi = g_0].
    \end{equation}
    Thus, combining \eqref{eq:stage_one} and \eqref{eq:stage_two} we get that $\chi$ is indeed uniformly distributed over all proper $q$-colorings of $T$.

    Next we show that the algorithm terminates with probability at least $1 - \varepsilon$ after $\mathcal{O}(\log_q(n/\varepsilon))$ rounds of \CONGEST.
    First we observe that for each component with diameter $d$ in $T_A$, we can compute the group labels for vertices in $T_A$ in $\mathcal{O}(d)$ rounds.
    In addition, sampling a uniformly random coloring of the subgraphs $T_i$ can be done in $\mathcal{O}(\mathrm{diam}(T_i))$ rounds for each $i$ in parallel.
    Hence, we only need to bound the probability that there exists a component induced by the set of active edges or a component induced by vertices with the same group label with large diameter.
    Consider any directed path $P$ of length $d$, starting at a vertex $v$ and going towards the root $r$.
    Note that there are at most $n$ such paths in $T$.
    Now assume that all edges on the path are active.
    Since the activation of an edge happens independently with probability $\frac{1}{k + 1}$, we get that the probability that all edges on $P$ are active is $(k+1)^{-d}$.
    Furthermore, the probability that all vertices on the path receive the same group label is also exactly $(k+1)^{-d}$.
    Thus, for $d \geq 2 \log_q(2 n / \varepsilon)$, the probability that all vertices on $P$ are active or have the same group label is at most $\varepsilon / (2 n)$.
    Since every path in $T$ of length $d$ contains a path towards the root of length at least $d / 2$, a union bound over all possible paths shows that with probability at least $1 - \varepsilon$ there is neither a path of active edges nor a path of vertices with the same group label of length greater than $4 \log_q(2n / \varepsilon)$.    
\end{proof}

\begin{algorithm*}[ht!]
	\caption{Efficient sampler of colorings in unrooted trees}
    \label{alg:exact_sampler_unrooted_trees}
	\begin{algorithmic}[1]
	\Statex \textbf{Input:} An $n$-vertex tree $T = (V,E)$, a perfect square $q = k^2$.
    \Statex \textbf{Output:} A proper $q$-coloring $\chi$ of $T$ such that $\chi \sim \pi_{q,T}$.
    \Statex 
    \Procedure{UniformSampler}{$v, T$}
        \State Activate each edge with probability $1/(k+1)$.
        \State Let $A$ denote the set of activated edges.
        \State Root each component of $T_A = (V,A)$ at an arbitrary vertex $r$.
        \State $g(v) \gets$ \Call{TopDownSampler}{$v,k,T_A$}
        \State Let $T_i$ denote the subgraph induced by the set of vertices $w$ with $g(w) = g(v) = i$.
        \State Root each component of $T_i$ at an arbitrary vertex.
        \State $c(v) \gets$ \Call{TopDownSampler}{$v,k,T_i$}
        \State \Return $(g(v), c(v))$
    \EndProcedure
    \end{algorithmic}
\end{algorithm*}

\begin{proof}[Proof of \Cref{thm:unrooted_at_least_4} for $q$ not a perfect square.]
    If $q$ is not a perfect square, we instead partition the color space $[q]$ into $k = \lfloor \sqrt{ q } \rfloor \geq 2$ groups $C_1,\dots,C_k$ of sizes $s_1,\dots,s_k$, each of which is either $\lfloor q / k \rfloor $ or $\lceil q / k \rceil $. 
    We activate each edge with probability $\alpha = (q/k - 1)/(q - 1)$.
    For each root $r_C$ of an active component $C$ of $T_A$, we now pick its group label according to the (non-uniform) distribution $\mathbb{P}[g(r_C) = i] = s_i / q$.
    For every vertex $v$ with a parent $p$ in $T_A$, we sample its group label $g(v)$ according to the distribution
    \[
        \mathbb{P}[g(v) = i \mid g(p) = j] = (s_i - k \cdot \mathds{1}[i = j])/(q - k).
    \]
    Note that for any child $v$ of the root $r_C$ the expression $\mathbb{P}[g(r_C) = i] \cdot \mathbb{P}[g(v) = j \mid g(r_C) = i]$ is symmetric in $i$ and $j$ for every $i, j \in [k]$.
    This shows that moving the root across one edge does not change the distribution and in particular, the distribution is independent of the root choice in any component of $T_A$.
    Now we show again that
    \[
        \mathbb{P}[g = g_0] = \mathbb{P}_{\chi \sim \pi_{q,T}}[g_\chi = g_0].
    \]
    Accounting for differing group sizes we now get that
    \[
        \mathbb{P}_{\chi \sim \pi_{q,T}}[g_\chi = g_0] = \frac{1}{q(q-1)^{n-1}} \cdot s_{g_0(r)} \cdot \prod_{vp \in E} (s_{g_0(v)} - \mathds{1}[g_0(p) = g_0(v)]) = \frac{s_{g_0(r)}}{q} \cdot \prod_{vp \in E} \frac{s_{g_0(v)} - \mathds{1}[g_0(p) = g_0(v)]}{q - 1}.
    \]
    Further, the distribution of the sampled group label satisfies, for any $i, j \in [k]$ with $i \neq j$ that
    \begin{align*}
        \mathbb{P}[g(v) = i | g(p) = j] &= \mathbb{P}[vp  \text{ is active}] \cdot \frac{s_i}{q - k} + \mathbb{P}[vp \text{ is not active}] \cdot \frac{s_i}{q} \\
        &= \frac{q/k - 1}{q - 1} \cdot  \frac{s_i}{q - k} + \frac{q - q/k}{q-1} \cdot \frac{s_i}{q} \\
        &= \frac{q \cdot s_i + q(k - 1) \cdot s_i}{q (q - 1) \cdot k}
        = \frac{s_i}{q - 1}.
    \end{align*}
    On the other hand, we have
    \begin{align*}
        \mathbb{P}[g(v) = i| g(p) = i] &= \mathbb{P}[vp  \text{ is active}] \cdot \frac{s_i - k}{q - k} + \mathbb{P}[vp \text{ is not active}] \cdot \frac{s_i}{q} \\
        &= \frac{q/k - 1}{q - 1} \cdot \frac{s_i - k}{q - k} + \frac{q - q/k}{q-1} \cdot \frac{s_i}{q} \\
        &= \frac{q \cdot (s_i - k) + q(k - 1) \cdot s_i}{q (q - 1) \cdot k}
        = \frac{s_i - 1}{q - 1}.
    \end{align*}
    Thus we get that $\mathbb{P}[g = g_0] = \mathbb{P}_{\chi \sim \pi_{q,T}}[g_\chi = g_0]$.
    The second stage stays largely unchanged with the only difference being that different groups use \Cref{alg:simple_diameter_sampler} with a palette size of either $\lfloor q / k \rfloor $ or $\lceil q / k \rceil $ depending on the number of colors in the group.
    Hence, the arguments of the previous proof apply which show that the output coloring is uniformly distributed.
    Since the activation probability $\alpha$ satisfies $\alpha \leq \frac{1}{k}$ and the probability that two adjacent vertices receive the same group label is also bounded by $1/k$, the runtime bound of the algorithm changes by only a constant factor compared to the previous analysis.
    Therefore, the algorithm terminates after $\mathcal{O}(\log_q n)$ rounds with high probability.
\end{proof}

\section{Sampling proper $3$-colorings in Unrooted Trees}\label{sec:unrooted_3}

In this section we show that an alternative algorithm based on a variation of the classical \textsc{Rake} and \textsc{Compress} tree decomposition by Miller and Reif \cite{MillerReif} is able to sample a uniformly random proper $3$-coloring in any $n$-vertex tree in $\mathcal{O}(\log n)$ rounds of \CONGEST.
The core idea behind the algorithm can be summed up in the following observation.
 
\begin{fact}\label{fact:colortriple}
    Let $T = (V,E)$ be a tree and $u, v \in V$ two vertices at distance two.
    Let $\chi \sim \pi_{3,T}$ denote a proper $3$-coloring of $T$ sampled uniformly at random.
    Then, the matrix $A_{i,j} := \mathbb{P}[\chi(u) = i \mid \chi(v) = j]$ satisfies
    \[
        A = 
        \begin{pmatrix}
            1/2 & 1/4 & 1/4 \\
            1/4 & 1/2 & 1/4 \\
            1/4 & 1/4 & 1/2
        \end{pmatrix}
        = \frac{1}{4} \cdot I_3 + \frac{3}{4} \cdot \left( \frac{1}{3} \cdot \mathbf{1}_{3 \times 3}\right) .
    \]
\end{fact}

This partition of the random color transition matrix has an immediate implication for distributed color sampling algorithms.
If we want to sample the colors of two vertices at distance two, we may let them sample colors independently of each other with probability $3/4$, as long as with probability $1/4$ both vertices always pick the same color.
In the following algorithm we will exploit this property by independently marking vertices as \emph{breakpoints} with probability $3/4$, which yields the following theorem:

\begin{restatable}{theorem}{ThmUnrootedThree}\label{thm:unrooted_3}
    There is a randomized Las Vegas algorithm that on any $n$-vertex tree $T$ samples a $3$-coloring of $T$ from the uniform distribution over all proper $3$-colorings of $T$.
    The algorithm always outputs a proper $3$-coloring and terminates after $\Oo(\log n)$ rounds
    of \CONGEST with high probability.
\end{restatable}

\begin{algorithm*}[ht!]
	\caption{Efficient sampler of $3$-colorings in unrooted trees}
    \label{alg:3_coloring_sampler}
	\begin{algorithmic}[1]
	\Statex \textbf{Input:} An $n$-vertex tree $T = (V,E)$
    \Statex \textbf{Output:} A proper $3$-coloring $\chi$ of $T$ such that $\chi \sim \pi_{3,T}$.
    \Statex 
    \Procedure{Rake}{$F, v$}
        \State Send and receive $\mathrm{ID}$ and $\mathrm{deg}_F$ to and from all neighbors in $F$.
        \IfThen{$\mathrm{deg}_F(v) = 0$}{drop out of $F$ and set $p_R(v) \gets \bot$.}
        \If{$\mathrm{deg}_F(v) = 1$} 
        \Comment{Let $u$ denote $v$'s only neighbor in $F$.}
            \IfThen{$\mathrm{deg}_F(u) > 1$ or $\mathrm{ID}(u) < \mathrm{ID}(v)$}{drop out of $F$, set $p_R(v) \gets u$ and inform $u$.}
        \EndIf
    \EndProcedure
    \Statex

    \Procedure{SampleRake}{$c, v$}
        \IfThenElse{$\{p_R(v),v\}$ is marked as a \emph{copy edge}}{$\chi(v) \gets c$}{$\chi(v) \gets \mathrm{Uniform}([3] \setminus \{ c \} )$}
        \State \Return $\chi(v)$
    \EndProcedure
    \Statex

    \Procedure{Compress}{$F, v$}
        \Comment{Let $u$ and $w$ denote the two neighbors of $v$.}
        \If{$v$ is a \emph{breakpoint}} 
            \State Drop out of $F$ together with both incident edges.
        \Else
            \State Mark both incident edges as \emph{copy edges}, but \emph{remain} in $F$.
        \EndIf
        \State Set $p_C(v) \gets (u,w)$ and inform $u$ and $w$.
    \EndProcedure
    \Statex

    \Procedure{SampleCompress}{$c,c',v$}
        \State \Return $\mathrm{Uniform}([3] \setminus \{ c,c' \} )$
    \EndProcedure
    \Statex

    \Procedure{UniformSampler}{$T, v$}
        \State $c(v) \gets$ \Call{3-Color}{$T,v$}
        \Comment{Arbitrary proper 3-coloring used only for scheduling.}
        \State Mark $v$ as a \emph{breakpoint} independently with probability $3/4$.
        \State $F \gets T, \chi(v) \gets \bot, p_R(v) \gets \bot, p_C(v) \gets \bot$.
        \Repeat
        \Comment{Stage one: Decomposing the tree}
            \State \Call{Rake}{$F,v$}
            \For{$i = 1,2,3$}
                \If{$v \in F, \mathrm{deg}_F(v) = 2$ and no incident edge is marked as a \emph{copy edge}}
                    \IfThen{$c(v) = i$}{\Call{Compress}{$F, v$}}
                \EndIf
            \EndFor
        \Until{$v \not\in F$}
        \Repeat
        \Comment{Stage two: Sampling in reverse order of the decomposition.}
            \State Receive colors from neighbors.
            \If{$v$ was removed in a \textsc{Rake}-step and $v$ is not \emph{pre-colored}}
                \If{$v$ was removed as an isolated vertex}
                    \State $\chi(v) \gets \mathrm{Uniform}([3])$.
                \ElsIf{$v$ has received color $c$ from $p_R(v)$}
                    \State $\chi(v) \gets$ \Call{SampleRake}{$c,v$}.
                \EndIf
            \EndIf
            \If{$\chi(v) \neq \bot$, $v$ is not \emph{pre-colored} and $v$ was acted on in a \textsc{Compress}-step}
                \State Send $\chi(v)$ to both neighbors in $p_C(v)$ and mark $v$ as \emph{pre-colored}.
            \EndIf
            \If{$v$ was acted on in a \textsc{Compress}-step and has received colors $c,c'$ from $p_C(v)$}
                \State $\chi(v) \gets$ \Call{SampleCompress}{$c,c',v$} and remove the \emph{pre-colored} mark from $v$.
            \EndIf
            \IfThen{$\chi(v) \neq \bot$ and $v$ is not \emph{pre-colored}}{send $\chi(v)$ to all neighbors in $T$.}
        \Until{$\chi(v) \neq \bot$ and $v$ is not \emph{pre-colored}}
        \State \Return $\chi(v)$
    \EndProcedure
    \end{algorithmic}
\end{algorithm*}

\begin{lemma}
    Let $T = (V, E)$ be an arbitrary tree and let $\chi: V(T) \to \{1,2,3\}$ denote the coloring computed by executing \Cref{alg:3_coloring_sampler} on $T$.
    Then, $\chi$ is uniformly distributed over all proper $3$-colorings of $T$.
\end{lemma}

\begin{proof}
    Consider the following sequential simulation of \Cref{alg:3_coloring_sampler}:
    We define an operation $o$ as a \textsc{Rake} or a \textsc{Compress} step acting on a single vertex $v$.
    We describe the decomposition stage of the algorithm as a sequence $(o_1,\dots,o_t)$ of operations, where we break ties for concurrent operations by the ID of the vertices they are acting on.
    Each operation is one of the following:

    \begin{description}[align=left, labelindent=\parindent,
                        leftmargin=*, widest=CC:, itemsep=-1pt]
        \item[R0:] raking an isolated vertex
        \item[R1:] raking a vertex of degree one, not incident to a copy edge
        \item[RC:] raking a vertex of degree one incident to a copy edge
        \item[CB:] compressing (removing) a breakpoint vertex of degree two not incident to a copy edge
        \item[CC:] creating two copy edges incident to a vertex of degree two not incident to a copy edge
    \end{description}
    
    Note that a single concurrent step of the distributed algorithm always operates on an independent set of vertices whose actions do not affect each other.
    Thus it is sufficient to show that the coloring sampled by this sequential simulation is uniformly distributed over all proper 3-colorings of $T$.
    For this purpose we consider the tree $H$ on the vertex set of all possible (partial) execution histories of the decomposition stage of our algorithm depending on the random breakpoint markings. There is an edge between two histories $h$ and $h'$ if and only if there is a single operation $o$ such that $h' = (h,o)$.
    If we consider $H$ as a rooted tree with the empty history as the root, then each non-leaf vertex $h \in V(H)$ either has one child $(h,o)$, where $o$ is a \textsc{Rake} operation, or exactly two children $(h,o)$ and $(h,o')$, corresponding to a \textsc{Compress} operation acting on a vertex $v$. If $v$ is marked as a breakpoint, operation $o$ compresses $v$, otherwise operation $o'$ marks its two incident edges as copy edges.
    Any execution of the algorithm is a path from the root (the empty history) to a leaf in $H$.
    In the sampling stage, the algorithm traverses the operations on the realized path in reverse order and ``undoes'' them according to the following rules, where $c$ and $c'$ denote the colors of adjacent vertices, if applicable:
    \begin{description}[align=left, labelindent=\parindent,
                        leftmargin=*, widest=CC:, itemsep=-1pt]
        \item[R0:] sample a uniform color from $[3]$
        \item[R1:] sample a uniform color from $[3] \setminus \{ c \} $
        \item[RC:] pick color $c$
        \item[CB:] sample a uniform color from $[3] \setminus \{ c, c' \} $
        \item[CC:] sample a uniform color from $[3] \setminus \{ c \} $ (both neighbors have the same color)
    \end{description}

    Let $F_k$ denote the forest obtained from $T$ after the first $k$ operations, and let $\widetilde{F_k}$ be $F_k$ with all copy edges contracted. 
    Further, we write $\chi_k$ to denote the (partial) random coloring of $T$ after undoing the operations $(o_t,\dots,o_{k+1})$.
    We claim that in the color sampling stage, the algorithm maintains the following invariants:
    \begin{description}[align=left, labelindent=\parindent,
                        leftmargin=*, widest=CC:, itemsep=-1pt]
        \item[I1:] For every copy edge in $F_k$, both endpoints (identified in $\widetilde{F_k}$ into a single contracted vertex) have the same color.
        \item[I2:] Lifting $\chi_k$ to $\widetilde{F_k}$ yields a uniform proper 3-coloring of $\widetilde{F_k}$ conditioned on the execution history $H_k = (o_1,...,o_k)$. The randomness is taken over the random breakpoint marks of vertices in later operations $(o_{k+1},\dots,o_t)$, as well as random samplings of colors of vertices in $F_k$.
    \end{description}

    First we argue that invariant \textbf{I1} is maintained.
    For any copy edge $e \in E[F_k]$, consider the operation $o_m$ with $m > k$ that removed $e$ from $F$, which has to be of type \textbf{RC}.
    The corresponding sampling operation then ensures that both endpoints receive the same color.
    Furthermore, the color of any endpoint can only change by undoing an operation of type \textbf{CC}, upon which the edge $e$ ceases to be a copy edge.

    Next, we prove \textbf{I2} by bottom-up induction on $H$.
    The base case of the induction are the leaves of $H$, which correspond to complete execution histories of the decomposition stage of our algorithm.
    As the decomposition only ends once $F$ is empty, the invariant trivially holds for any leaf $h \in H$.

    For the induction step, fix a (non-leaf) history $h \in H$ and assume that the invariant holds for all histories $h' = (h,o)$ that extend $h$ by a single operation $o$.
    Let $F$ denote the forest after executing all operations in $h$ and $\widetilde{F}$ denote the forest after contracting all \emph{copy edges} in $F$.
    If $h$ has exactly one child history $(h,o) \in H$, then the operation $o$ must be a \textsc{Rake} operation.
    Let $\widetilde{F_o}$ denote the contracted forest after executing all operations in $(h,o)$ and suppose $\widetilde{F_o}$ has $\ell$ components of sizes $n_1, \dots, n_{\ell}$.
    By our induction hypothesis, $\chi$ is a uniform proper $3$-coloring of $\widetilde{F_o}$, 
    which takes any fixed proper coloring $\chi_0$ of $\widetilde{F_o}$ with probability $\prod_{i=1}^{\ell}\tfrac{1}{3 \cdot 2^{n_i-1}}$.
    Now we want to show that $\chi$ is a uniform proper $3$-coloring of $\widetilde{F}$.
    We distinguish the following cases:
    \begin{description}[style=unboxed,
                        leftmargin=0pt,
                        labelindent=0pt,
                        itemsep=2pt,
                        ]
        \item[R0:] If $o$ is raking an isolated vertex $v$, then $\wt{F} = \wt{F_o}\sqcup \{v\} $ and the algorithm assigns $\chi(v)$ a uniformly random color independently of all previously assigned colors. 
        Since $\wt{F}$ has one more component than $\wt{F_o}$ and the extra component has size one, this makes the probability of a particular coloring occurring $\frac{1}{3}\prod_{1}^{\ell}\frac{1}{3 \cdot 2^{n_i-1}}$, as desired.
        
        \item[R1:] If $o$ is raking a vertex $v$ with neighbor $w$ such that $vw$ is not a \emph{copy edge}, then $\wt{F}$ has the same number of components as $\wt{F_o}$, with one component containing one additional vertex.
        Here, the algorithm assigns $\chi(v)$ a uniformly random color different from $\chi(w)$, making the probability of a particular coloring $\frac{1}{2}\prod_{1}^{\ell}\frac{1}{3 \cdot 2^{n_i-1}}$, as desired.
        \item[RC:] If $o$ is raking a vertex $v$ of degree one incident to a copy edge, then $v$ has a parent in $F$ but it is in the same contracted vertex as its parent, and $\wt{F} = \wt{F_o}$. And since in this case the raked vertex $v$ copies the color of its parent, the invariant is maintained.
    \end{description}
    If instead $h$ has two children $(h,o)$ and $(h,o')$ in $H$, then both operations $o,o'$ must be \textsc{Compress} operations acting on a vertex $v \in V$.
    Suppose that $o$ is the operation that removes $v$ and $o'$ is the operation that marks both incident edges of $v$ as \emph{copy edges}.
    Note that the previous history $h$ is independent of whether $v$ is marked as a \emph{breakpoint} or not since $v$ cannot have been acted on by a previous \textsc{Compress} operation.
    Therefore, conditioned on $h$, operation $o$ occurs with probability $3/4$ and operation $o'$ occurs with probability $1/4$.
    Let $u$ and $w$ be the neighbors of $v$ in $F$ and note that neither $uv$ nor $vw$ can be marked as a \emph{copy edge} in $F$ already. 
    Let $F_o$ and $F_{o'}$ denote the forests after executing $(h,o)$ and $(h,o')$, respectively and fix an arbitrary proper $3$-coloring $\varphi$ of $\widetilde{F}$.
    Further, let $A$ and $B$ denote the components of $u$ and $w$ in $\widetilde{F_o}$, respectively.
    Without loss of generality, assume that $A$ and $B$ are the only components in $\widetilde{F_o}$, as any other component would only contribute a constant factor to the probability distribution.
    If $\varphi(u) \neq \varphi(w)$, then $\varphi$ can only arise from the history $(h,o)$. Since $u$ and $w$ occupy different colors, there is only one valid choice left for $v$. Applying the induction hypothesis on the components $A$ and $B$ then yields
    \begin{align*}
        \mathbb{P}[\chi = \varphi \mid h] &= \frac{3}{4} \cdot \mathbb{P}[\chi(v) = \varphi(v) \mid \chi(u) = \varphi(u), \chi(w) = \varphi(w), (h,o)] \cdot \mathbb{P}[\chi|_A = \varphi|_A \mid (h,o)] \cdot \mathbb{P}[\chi|_B = \varphi|_B \mid (h,o)] \\
        &= \frac{3}{4} \cdot \frac{1}{3  \cdot 2^{\lvert A \rvert - 1}} \cdot \frac{1}{3  \cdot 2^{\lvert B \rvert - 1}} = \frac{1}{3 \cdot 2^{\lvert A \rvert + \lvert B \rvert }}.
    \end{align*}
    In the other case that $\varphi(u) = \varphi(w)$, both the histories $(h,o)$ and $(h,o')$ are consistent with $\varphi$. However, now $v$ picks uniformly between two different colors.
    Further, in $\widetilde{F_{o'}}$ the vertices $u, v, w$ get contracted and thus their component has size $\lvert A \rvert + \lvert B \rvert - 1$. Thus we get
    \begin{align*}
        \mathbb{P}[\chi = \varphi \mid h] = \frac{3}{4} \cdot \frac{1}{2} \cdot \frac{1}{3  \cdot 2^{\lvert A \rvert - 1}} \cdot \frac{1}{3  \cdot 2^{\lvert B \rvert - 1}} + \frac{1}{4} \cdot \frac{1}{2} \cdot \frac{1}{3 \cdot 2^{\lvert A \rvert + \lvert B \rvert - 2}} = \frac{1}{3 \cdot 2^{\lvert A \rvert + \lvert B \rvert }}.
    \end{align*}
    Since the size of the component containing $v$ in $\widetilde{F}$ is $\lvert A \rvert + \lvert B \rvert + 1$, this shows that $\chi$ is uniformly distributed over all proper $3$-colorings of $\widetilde{F}$.

    Thus we have shown that if for all possible histories $(h, o)$, the algorithm had a uniform proper $3$-coloring of $\wt{F_o}$, then it also has a uniform proper $3$-coloring of $\wt{F}$, so that the invariant also holds for $h$. 
    By induction, the invariant also holds for the empty history. 
    That is, in the color sampling stage, when the algorithm has finished undoing all the decomposition steps, the resulting forest is the original tree $T$, there are no \emph{copy edges} in $T$ and the resulting coloring is uniform on $T$. 
\end{proof}

\begin{lemma}
    Let $T = (V, E)$ be an arbitrary $n$-vertex tree.
    Then, \Cref{alg:3_coloring_sampler} terminates after $\mathcal{O}(\log n)$ rounds of \CONGEST with high probability.
\end{lemma}

\begin{proof}
    For the purpose of analysis we root $T$ at an arbitrary vertex $r \in V$.
    Note that our actual algorithm does not need to root the tree.
    We set $t = 100 \lfloor \log_2 n \rfloor$ and show that after $t + 1$ iterations of \textsc{Rake} and \textsc{Compress}, every vertex has been removed from the tree with high probability.
    Let $F_i$ denote the set of remaining vertices after the $(i+1)$-th \textsc{Rake} step.
    Fix a vertex $v \in V$, write $C(v)$ to denote the set of children of $v$ in $T$ and let $s(v)$ denote the size of the subtree rooted at $v$.
    Now consider any $i \geq 1$ such that $v \in F_i$ and $v$ is not an isolated vertex in $F_i$.
    Since $v$ was not removed by a \textsc{Rake} operation from $F_{i-1}$ and it still has a neighbor in $F_{i}$, it has to have at least two neighbors in $F_{i- 1}$.
    Furthermore, if $v$ is not incident to a \emph{copy edge} after applying the \textsc{Compress} step to $F_{i - 1}$, then it must even have at least two children in $F_{i - 1}$, since it was not removed by a \textsc{Compress} operation.
    Hence, for any vertex $u \in V$ and any $i \geq 1$ such that $u$ is not isolated in $F_i$, we define $\mathrm{child}_i(u)$ as follows:
    If $u$ has at least two children in $F_{i - 1}$, we pick a vertex $w \in C(u) \cap F_{i - 1}$ such that $s(w) \leq s(u) / 2$, set $\mathrm{child}_i(u) = w$ and call $w$ a \emph{good child} of $u$.
    Otherwise, pick any vertex $w \in C(u) \cap F_{i - 1}$ and set $\mathrm{child}_i(u) = w$.
    Note that in both cases $\mathrm{child}_i(u)$ is not isolated in $F_{i-1}$ as it is adjacent to $u$.
    Now suppose $F_t$ is not empty.
    Then there must be a non-isolated vertex $v$ in $F_{t-1}$.
    Consider the path $P = (v_{t-1},v_{t-2},\dots,v_0)$ in $T$ such that $v_{t-1} = v \in F_{t-1}$ and $v_{i-1} = \mathrm{child}_i(v_i) \in F_{i-1}$ for all $1 \leq i < t$.
    We split the path into $30 \lfloor \log_2 n \rfloor $ vertex-disjoint sub-paths $(x,y,z)$ starting from the lower end $v_0$ of the path.
    If all three vertices in a triple $(x,y,z)$ of consecutive vertices are marked as breakpoints, then neither $xy$ nor $yz$ can be marked as a copy edge and thus $z$ must be a good child of $y$ and we call $(x,y,z)$ a \emph{good triple}.
    Hence, the path $P$ contains at most $\lfloor \log_2 n \rfloor $ good triples.
    We show that such a path does not exist in $T$ with high probability.
    Consider an arbitrary fixed path $Q$ of length exactly $t - 1$, starting at a fixed vertex $v$ and going towards the root in $T$. 
    Then, the path $Q$ is uniquely determined by its starting point $v$ and it contains at least $30 \lfloor \log_2 n \rfloor $ vertex-disjoint triples $(x,y,z)$ of consecutive vertices.
    The probability that any fixed triple is good is $\alpha = (3/4)^3 > \frac{1}{3}$, independently of all other triples in $Q$.
    Let $X$ denote the number of good triples in $Q$.
    Then, $\mathbb{E}[X] \geq  10 \lfloor \log_2 n \rfloor$ and a Chernoff bound shows that
    \[
        \mathbb{P}[X \leq \lfloor \log_2 n \rfloor ] \leq \mathbb{P}[X \leq 1 / 10\cdot \mathbb{E}[X]] \leq \exp(- 2 \mathbb{E}[X] / 5) \leq \exp(- 4 \lfloor \log_2 n \rfloor) \leq \frac{1}{n^2}.
    \]
    A union bound over all starting vertices $v \in V$ then yields that no vertex remains in $F_t$ with high probability.
    Thus, the decomposition stage of the algorithm terminates after $\mathcal{O}(\log n)$ rounds with high probability.
    Computing the initial $3$-coloring can be done in $\mathcal{O}(\log n)$ rounds using \cite[Corollary 56]{BE10}.
    For the sampling stage, we traverse the layers computed by the decomposition stage in reverse order. 
    Sampling the colors of vertices removed in a single layer takes constant rounds and thus the entire algorithm terminates in $\mathcal{O}(\log n)$ rounds with high probability.
\end{proof}

\section*{AI Declaration}

We started this project with the goal of improving the color sampling algorithms presented in \cite{DaniV26}.
Initially, we succeeded in finding a faster algorithm for approximate sampling in unrooted trees using a recursive decomposition technique based on Rake and Compress running in $\mathcal{O}(\log_q^2(n / \varepsilon) )$ rounds of \CONGEST.
During the write-up process we asked Claude Opus and GPT Astra whether our algorithm can be improved.
With this input, it first provided the algorithm for rooted trees, and with some human guidance also provided the algorithms for unrooted trees. The authors have subsequently understood those algorithms and proofs, and wrote the proofs as they appear in this paper. The authors assume full responsibility for all results presented in this paper.

\newpage
\printbibliography
\end{document}